# Transform-free time-domain demodulation and end-to-end neural network for optical frequency-domain reflectometry

Zikang Liu, Weilin Xie[*], Xiang Zheng, Yide Huang, Zhaoheng Liu, Bowen Li, Congfan Wang, Qiang Yang[*], Wei Wei and Yi Dong

Key Laboratory of Photonics Information Technology, Ministry of Industry and Information Technology, School of Optics and Photonics, Beijing Institute of Technology, Beijing 100081, China

[*] Correspondence wlxie@bit.edu.cn (W. Xie) 7520250170@bit.edu.cn (Q. Yang)

**ABSTRACT**

Existing distributed strain demodulation in optical frequency-domain reflectometry relies on Fourier-transformed intensity-correlation or phase-based methods, where intensity cross-correlation suffers from spectral windowing and low-overlap false peaks under large strain while phase tracking fails under unwrapping ambiguity. Here we propose a transform-free time-domain demodulation method and, built directly on this principle, an end-to-end time-domain neural network architecture that recover signed distributed strain straight from paired real beat waveforms without any Fourier transform. Our deterministic method, LagLens, decouples strain-induced inter-sweep time displacement from position-encoding internal delays via fixed quadrature projections and spatial consensus. Extending this principle into a compact network, SweepWeave jointly learns waveform encoding, sparse cross-sweep time-segment pairing and continuous strain readout. On simulated 63-m fibres under a 2-GHz sweep, LagLens and SweepWeave achieve near-full-range single-reference recovery across 95.2% and 94.4% of the sweep and resolve 20 and 12-nε increments over 5 m, surpassing enhanced spectral-correlation and spectral-input neural baselines while SweepWeave requires only 0.534 GFLOP and 0.384 ms resident GPU latency per pair. Both routes demonstrate loop-consistent fixed-reference tracking across 5,500 piezoelectric sweeps and cut nominal-mould error on archived epoxy-curing scans from 223.3 to 36.5 με after lightweight decoder adaptation, establishing a fast, wide-range and high-resolution time-domain sensing paradigm.

## 1. Introduction

A single optical fibre can continuously reveal both where a structure deforms and how much strain it experiences. In optical frequency-domain reflectometry (OFDR), Rayleigh backscattering arising from microscopic refractive-index fluctuations interferes with a coherent reference field during a linear laser frequency sweep. Because beat frequency scales with propagation delay, the oscillation rate maps scattering returns along the fibre, whereas interference within any local section forms a reproducible Rayleigh fingerprint. Axial strain alters the relative optical paths among scatterers and shifts this fingerprint proportionally along the optical frequency axis.[1–3]

Existing OFDR demodulation relies primarily on two frequency-domain paradigms: intensity-based spectral correlation and phase-based tracking. In conventional intensity-based demodulation, a short-time Fourier transform (STFT) first converts the reference and measurement beat waveforms into local Rayleigh amplitude spectra, after which cross-correlation analysis (CCA) searches for the spectral shift at each spatial window. Beyond instrumental distortions from sweep nonlinearity, laser phase noise and polarisation fading,[4–7] this transform-then-correlate intensity pipeline imposes coupled limits on spatial resolution, strain sensitivity, measurable range and arithmetic cost. A short spatial window leaves few independent spectral features for reliable matching, whereas a wide window averages across strain gradients.[8–13] Under large strain, shrinking spectral overlap allows accidental correlation sidelobes to exceed the true peak, while discrete lag sampling and dense correlations across hundreds of spatial windows limit fine sensitivity and computational efficiency.

Phase-based demodulation and frequency-domain refinements relieve individual constraints without resolving this trade-off jointly. Phase-based OFDR extracts local phase differences after Fourier transformation to achieve high sensitivity to weak perturbations, yet its usable range is restricted by spatial sampling density and phase-unwrapping ambiguity across steep gradients or large strain excursions.[14–19] Within intensity-based matching, local similarity metrics, spectral registration and joint spatial–spectral pattern matching widen the measurable span,[20–25] but still depend on windowed spectra and remain vulnerable to distance-dependent phase noise and reference selection.[26–28] Relaying intermediate references maintains spectral overlap during progressive loading, yet accumulates incremental drift along the loading history. Accelerating correlation on dedicated hardware reduces execution time while retaining the underlying low-overlap spectral failure limit.[29]

Recent neural estimators have improved noise tolerance and inference speed in OFDR using local Rayleigh spectra, physics-guided losses, correlation maps or pre-windowed Rayleigh amplitude pairs.[30–33] Because these networks still operate on frequency-transformed spectra or pre-segmented window representations, their dynamic range, strain resolution and front-end computation remain bounded by the upstream signal decomposition. A laser sweeping linearly across optical frequency, however, scans the Rayleigh fingerprint directly in time. A strain-induced frequency shift therefore manifests natively as a relative time displacement between paired beat waveforms, raising a fundamental question: can distributed strain be demodulated directly in the time domain without any Fourier transform, and can that physical principle be realised in an end-to-end time-domain neural architecture? The central challenge is that every raw time sample superimposes backscattered light from the entire fibre, requiring a time-domain demodulator to determine the inter-sweep time displacement and isolate the responsible fibre section simultaneously.

Here we address this challenge with two core advances that depart from existing frequency-domain intensity and phase paradigms. First, we propose a transform-free time-domain demodulation method, LagLens, that decouples strain from position directly on paired real beat waveforms using two time coordinates: inter-sweep displacement encodes strain, while internal delay within the overlapping interval encodes scattering position. Without applying a Fourier transform or STFT and without trained parameters, LagLens localises each candidate shift via fixed quadrature projections of delayed waveform products and resolves continuous strain through overlap weighting, phase agreement, spatial voting and sub-grid peak interpolation.[34,35] Second, built directly upon this dual-coordinate time-domain principle, we design an end-to-end time-domain neural network architecture, SweepWeave, which integrates a shared strided waveform encoder, learned sparse cross-sweep time-segment pairing, position–channel dilated convolutions and a continuous probability-offset readout into a single compact inference graph, eliminating both intermediate spectral transforms and discrete peak search.[36,37] Aligning full-sweep waveforms with spatial and channel context suppresses false matches even at minimal overlap to enable near-full-range single-reference demodulation, continuous sub-grid and offset readouts deliver nanostrain-level resolution, and strided token compression with sparse diagonal time-pair pruning keeps computation low and latency sub-millisecond. We benchmark both time-domain routes on simulated fibres against enhanced spectral-correlation, two-dimensional spatial–spectral matching, phase unwrapping and a parameter-matched spectral-input neural network, dissect the learned time-pairing mechanism and retrained ablations, and validate real-world consistency and transfer on fixed-reference piezoelectric loading and public curing-epoxy records.[38–40]

# 2. Results

## 2.1 Two time coordinates separate strain from position

A photodetector converts the interference between reference light and Rayleigh backscatter into a beat signal. An analogue-to-digital converter samples separate reference and measurement sweeps at 50 MS/s to give $x_r[n]$ and $x_m[n]$ (Fig. 1a). Both methods map the two real waveforms of 50,000 samples each to signed strain at 251 positions without applying a fast Fourier transform (FFT) or an STFT to either input.

A uniform strain shifts the contribution of a fibre section along the sweep. For a positive trial shift h we compare measurement sample t with reference sample t + h. Moving the measurement trace to the right displays this pairing (Fig. 1b). Returns from other sections need not align. LagLens varies an internal delay d within the overlap. The phase accrued with d depends on position, so fixed sine and cosine projections locate the match. Voting across neighbouring sites and shifts precedes peak interpolation (Fig. 1c).

SweepWeave learns spatial filters and time pairing jointly. A shared encoder produces 125 two-component tokens per sweep and position. Two bilinear products compare every reference token with every measurement token. Each channel pools selected pairs and their energies. The convolutional decoder combines local evidence with its distribution along the fibre to predict channel probabilities and offsets (Fig. 1d). After staged training, the student network alone estimates strain without LagLens or a discrete peak search.

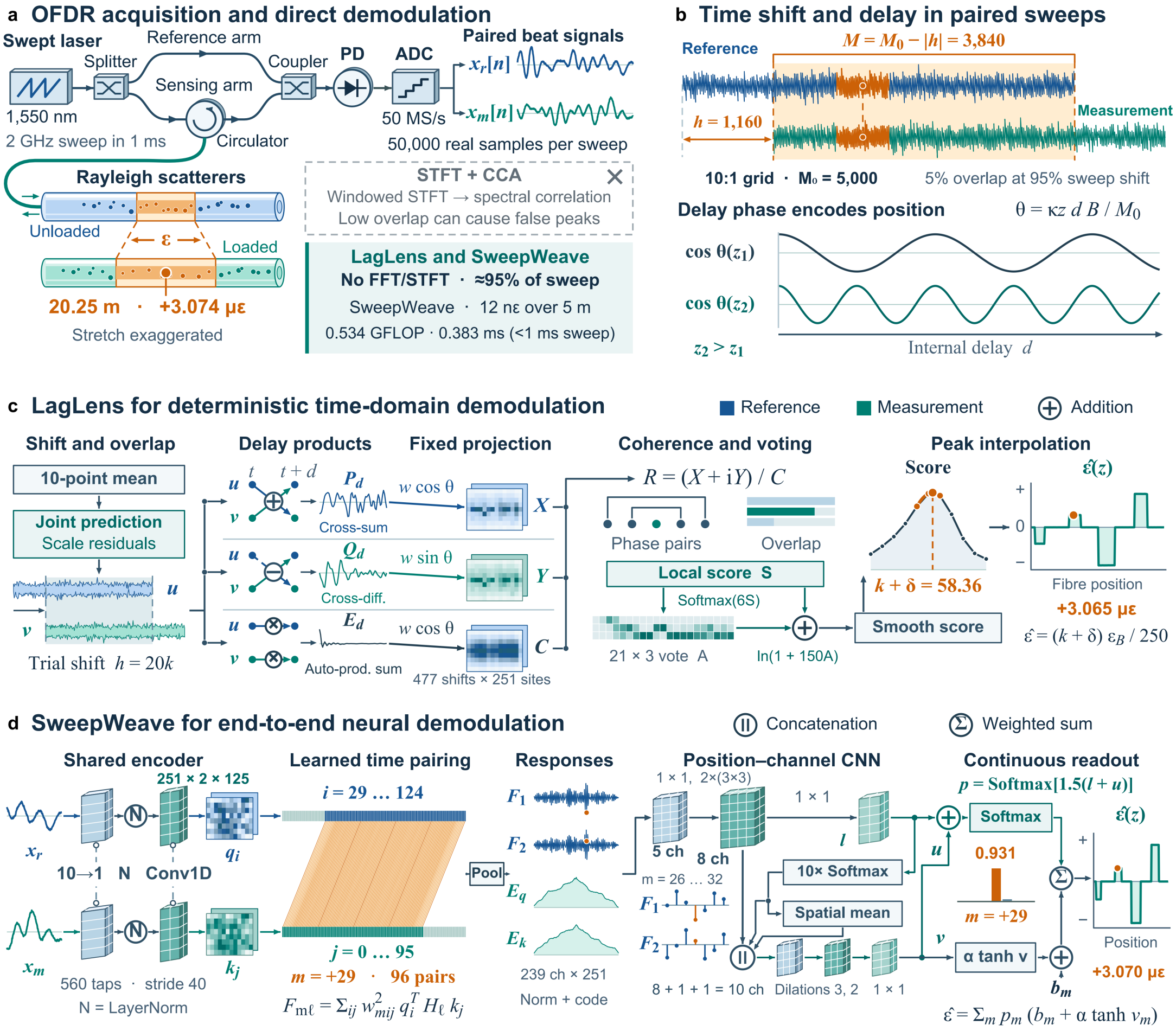

**Fig. 1 OFDR acquisition and time-domain strain demodulation. a,** Simulated acquisition and exaggerated local extension. SweepWeave timing refers to the first GPU-resident benchmark. **b,** Conditioned beats after tenfold compression. Amber marks paired indices in a common aperture, not equality of the mixed signals. **c,** The dashed cross-product is subtracted. The energy term sums both autocorrelations. Softmax weights are averaged over 21 sites and three shifts. **d,** Signed bilinear responses and energies span 239 channels. The inset resolves channels 26–32. Eight features, a scaled probability and its spatial mean form the ten-channel decoder input.

At 20.25 m the imposed strain was +3.074 µε. LagLens and SweepWeave selected the same coarse displacement of $58 \times 20 = 29 \times 40 = 1,160$ compressed samples, equivalent to 11,600 original samples. LagLens refined the shift index to 58.36 and returned +3.065 µε. SweepWeave assigned probability 0.931 to channel +29 and returned +3.070 µε. The strongest absolute response of the first bilinear map was negative at +29. The second map reached its positive maximum at +28.

## 2.2 Abrupt changes concentrate the error in a small fraction of the fibre

We generated 12 loads on each of 64 independently simulated 63-m fibres. We retained all 251 positions per profile, including the fibre ends and load boundaries. Both estimators recovered adjacent sections of opposite sign (Fig. 2a). Across 192,768 estimates the mean absolute error (MAE) was 0.0779 με for LagLens and 0.0450 με for SweepWeave. Resampling whole fibres gave 95% confidence intervals of 0.0737–0.0820 and 0.0420–0.0481 με. An independent repeat gave 0.0843 and 0.0420 με.

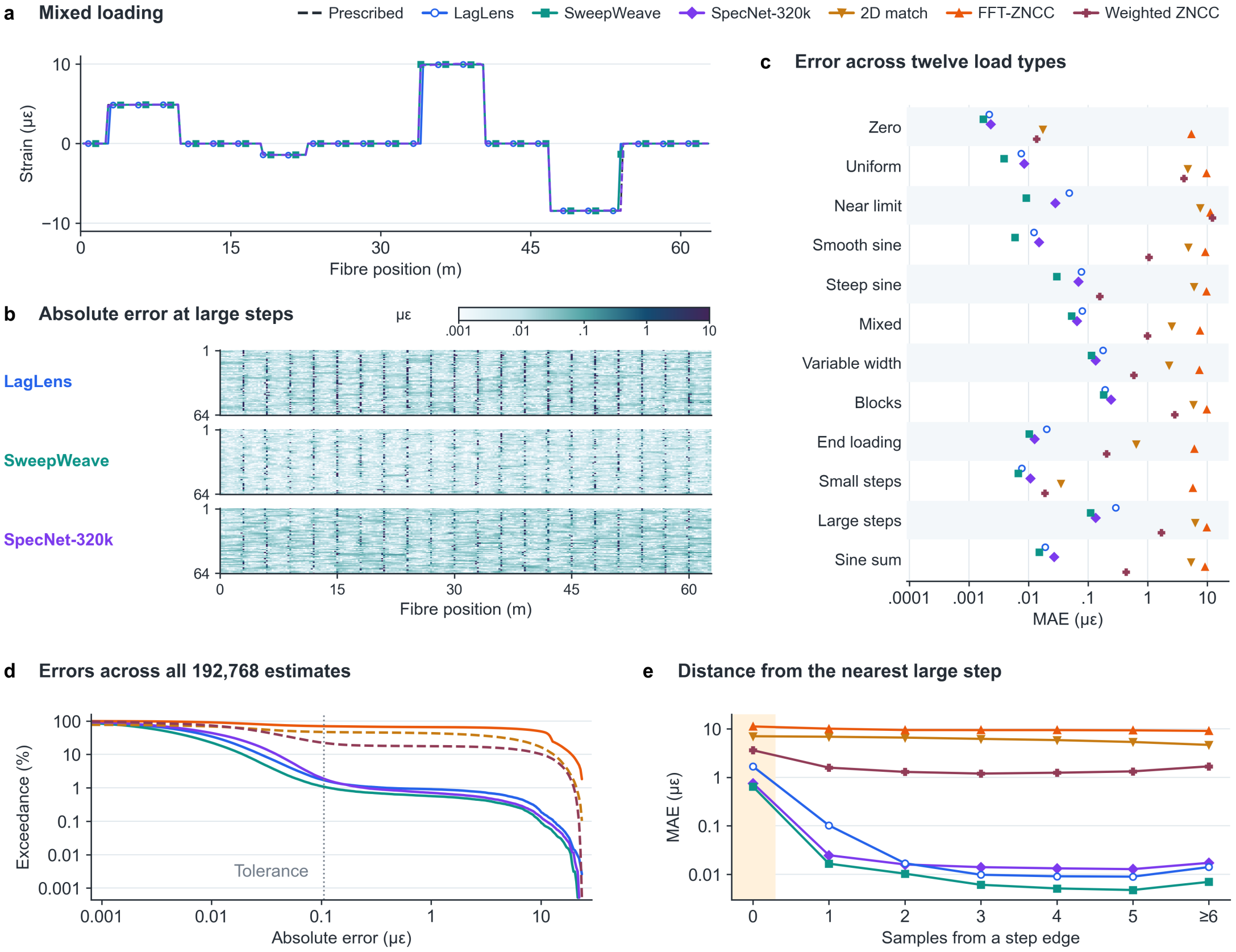

**Fig. 2 Spatial origin of large errors on simulated fibres.** **a,** Mixed loading on fibre 961413. All three estimates nearly coincide away from transitions. **b,** Absolute errors at large steps, with 64 fibres per map in seed order. **c,** MAE by load. **d,** Exceedance across all positions. The dotted line marks 0.10504 με. **e,** Distance to the nearest site flanking a large step. Weighted ZNCC multiplies the local correlation by the square root of the overlap fraction.

Large steps separated the estimators most clearly (Fig. 2b,c). MAE was 0.291 με for LagLens, 0.109 με for SweepWeave and 0.134 με for a similarly sized spectral network, SpecNet-320k. The 40 sites flanking changes accounted for 91.7% and 93.5% of the absolute error of the two time-domain estimators. All methods produced occasional large errors (Fig. 2d,e). SpecNet-320k averaged 0.0622 με over all profiles. After matching the student training budget, the corresponding time-domain error was 0.0592 με but its large-step error rose to 0.146 με.

The distinction between pointwise and profile recovery was substantial. At a tolerance of 0.10504 με, 98.31% and 98.92% of individual estimates passed. Requiring every position to pass left 321 and 381 of 768 profiles. A small pointwise error rate can therefore coexist with frequent local failures along a fibre.

## 2.3 Near-full sweep coverage depends on the length of the load

A 2-GHz sweep at 1,550 nm corresponds to 13.13 με. We required 95% of interior estimates to fall within 0.10504 με at every level from zero, for each sign. LagLens, SweepWeave and SpecNet-320k reached ±12.50, ±12.40 and ±12.00 με, respectively, or 95.2%, 94.4% and 91.4% of the sweep (Fig. 3a,b). Extending FFT-based zero-normalised cross-correlation (FFT-ZNCC) to ±95.2% produced spurious short-overlap peaks even at zero strain. Weighting by overlap restored a contiguous 28.6% range.

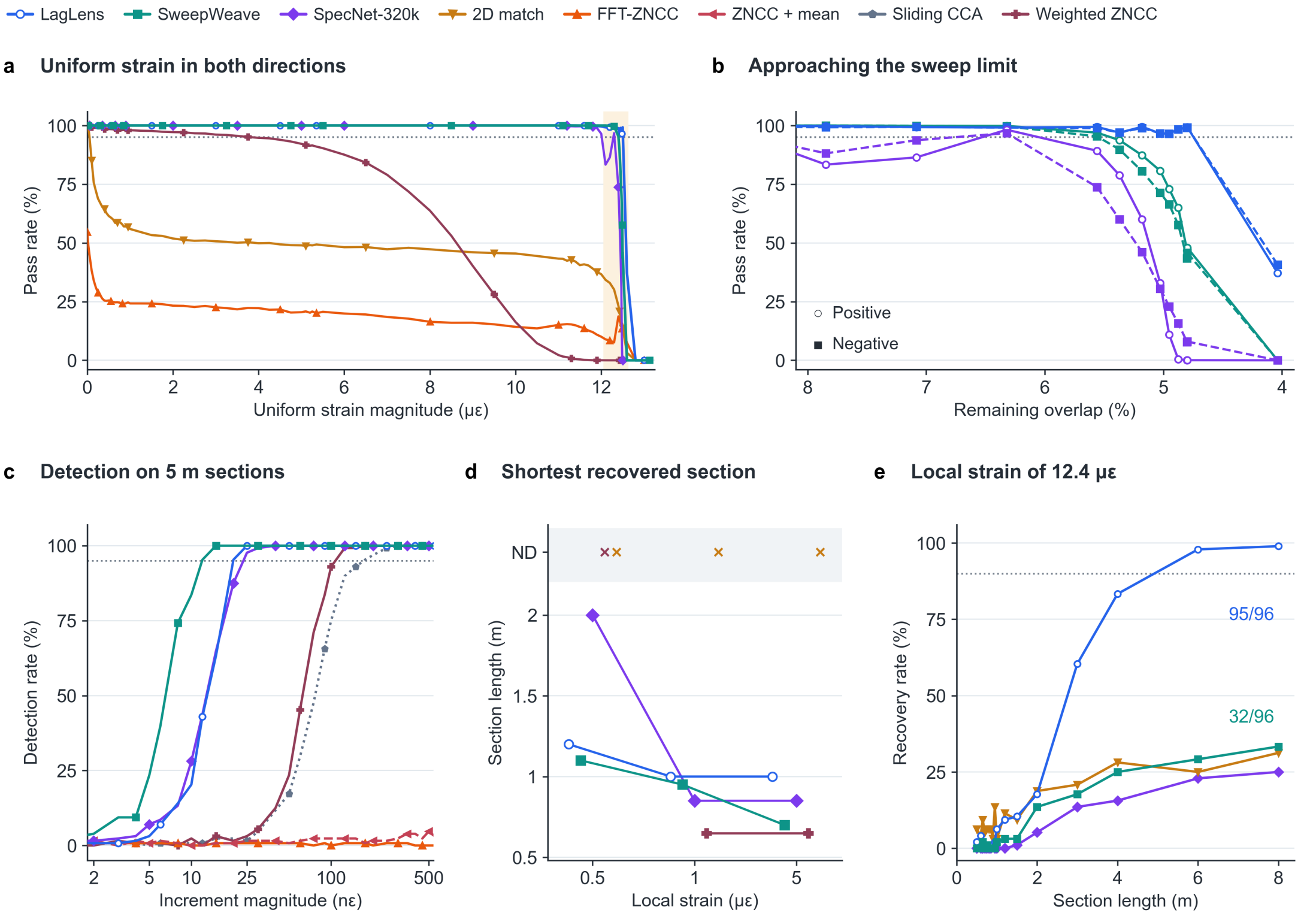

**Fig. 3 Sweep coverage and detection of local strain. a,** Lower directional pass rate on 64 fibres and 201 sites per fibre. **b,** Rates by sign near the sweep limit. **c,** Detection on 128 fibres. The criterion extends to 2,000 nε. **d,** Shortest length meeting the recovery rule for that and all longer sections. Crosses indicate no qualifying length through 8 m. **e,** Local recovery at 12.4 με. Counts show 8 m results. The conventional sliding comparator retains its original integer readout.

On a 5-m section, LagLens and SweepWeave detected increments of either sign at 20 and 12 nε, respectively (Fig. 3c). The corresponding thresholds for SpecNet-320k, weighted FFT-ZNCC and integer sliding correlation were 25, 125 and 175 nε. Neither unrestricted ZNCC nor a three-site mean of its estimates met the sustained detection criterion. Both time-domain limits held on 128 additional fibres, with false-alarm rates of 3.78% and 3.91%.

At 1 με the shortest recovered sections measured 1.00 m for LagLens, 0.95 m for SweepWeave and 0.65 m for weighted FFT-ZNCC. The order changed near the sweep boundary. For an 8-m section at 12.4 με, LagLens recovered 95 of 96 cases, SweepWeave 32, SpecNet-320k 24 and the weighted correlator none (Fig. 3d,e). The uniform limit therefore cannot predict recovery of a short local load.

## 2.4 Excluding positions beyond the fibre improves transfer

Changing the sweep bandwidth rescales the spatial coordinate of a beat waveform. We regenerated signals at 1, 2 and 4 GHz on 12, 24 and 30-m fibres, keeping the fractional displacements fixed. Across the nine settings LagLens gave an MAE of 0.020–0.099 με. For the original neural decoder the range was 0.0129–2.021 με. At 12 m and 1 GHz only 23 of 251 positions lay within the fibre, yet all positions contributed to the decoder’s spatial mean.

Excluding positions beyond the known fibre end before decoding reduced the error at that setting from 1.980 to 0.0234 με without fitting a parameter (Fig. 4a,b). We introduced the change after inspecting the first grid. On 16 independent fibres the corresponding error fell from 1.943 to 0.0122 με.

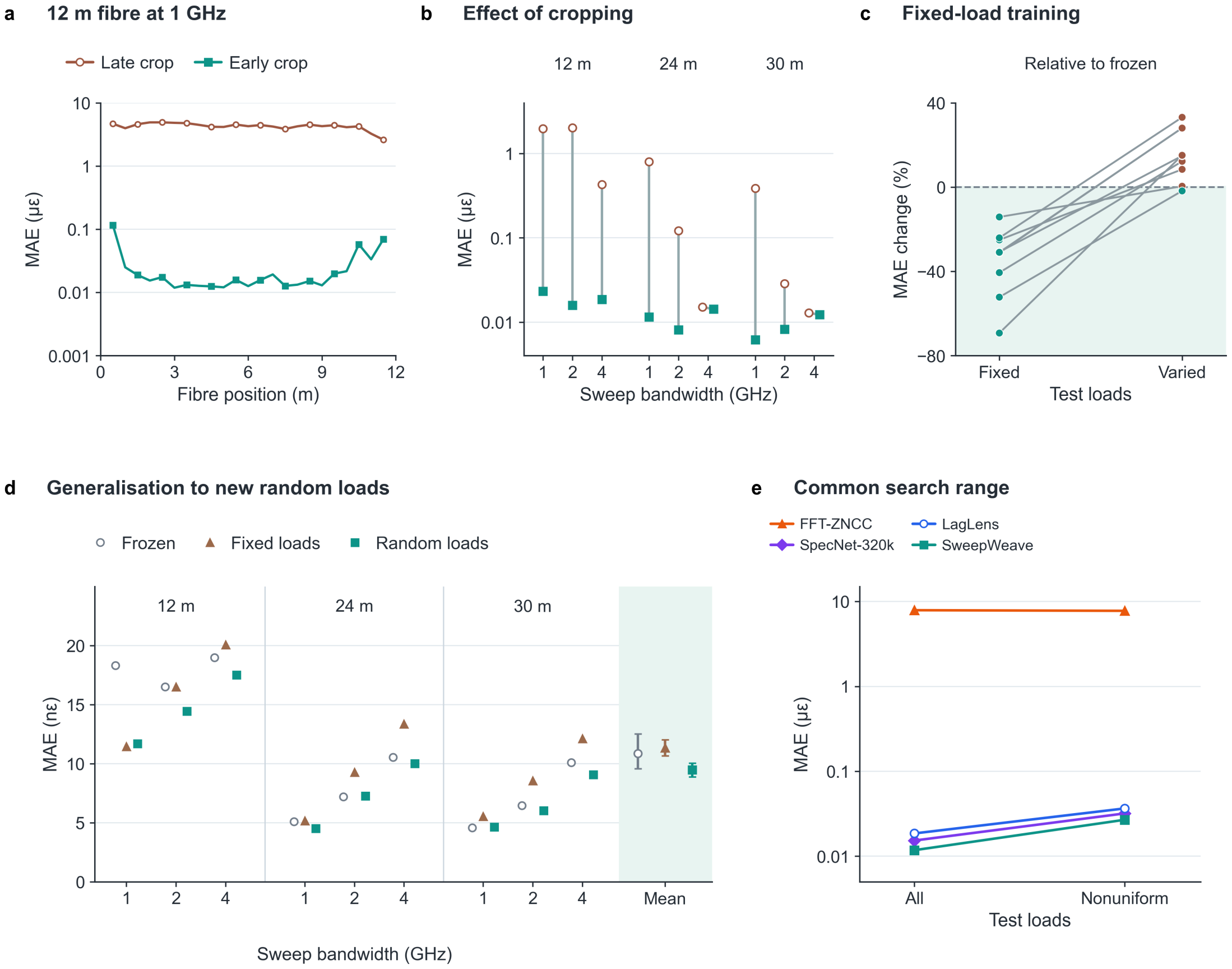

**Fig. 4 Fibre length and loading pattern govern transfer. a,** Position-wise error on 32 fibres at 1 GHz. Early and late cropping remove sites beyond the fibre before and after decoding. **b,** All prescribed loads across nine length–bandwidth combinations. **c,** Change from the frozen decoder after training on fixed loads. **d,** Random-load tests on 16 new fibres per setting. Whiskers show 95% fibre-bootstrap intervals. **e,** Profiles within 40% of the sweep. Both networks use early cropping. Only SweepWeave uses the setting-specific decoder in this comparison.

We next retrained the 3,034 decoder parameters separately for each setting. Training on a fixed load programme improved performance on new fibres carrying the same loads, but increased error in eight of nine settings when amplitudes and boundaries changed (Fig. 4c). Randomising the training loads improved performance in seven settings on a further independent test (Fig. 4d). The equal-weight MAE across settings fell from 0.01087 to 0.00948 με, a reduction of 12.8%, with a 95% confidence interval of 4.6–22.3%. Training on fixed loads gave 0.01134 με.

Within 40% of the sweep, early cropping reduced the nonuniform-load MAE of frozen SpecNet-320k from 0.1845 to 0.0319 με. Frozen SweepWeave, its adapted decoder and LagLens gave 0.0281, 0.0269 and 0.0366 με, respectively (Fig. 4e). The unrestricted correlator gave 7.76 με. We retained the original SweepWeave weights for the 63 m simulations and PZT measurements.

## 2.5 Time pairing determines which displacement a channel measures

We examined all 239 channels in the trained and pruned network. Every one of the 15,595 nonzero weights linked a reference token i to a measurement token j satisfying $i - j = m$ for channel m (Fig. 5a,b). The central channel used 125 pairs and each outermost channel used six. This pattern links channel index to an observable relative delay. It emerged under supervision by load level and magnitude-based pruning.

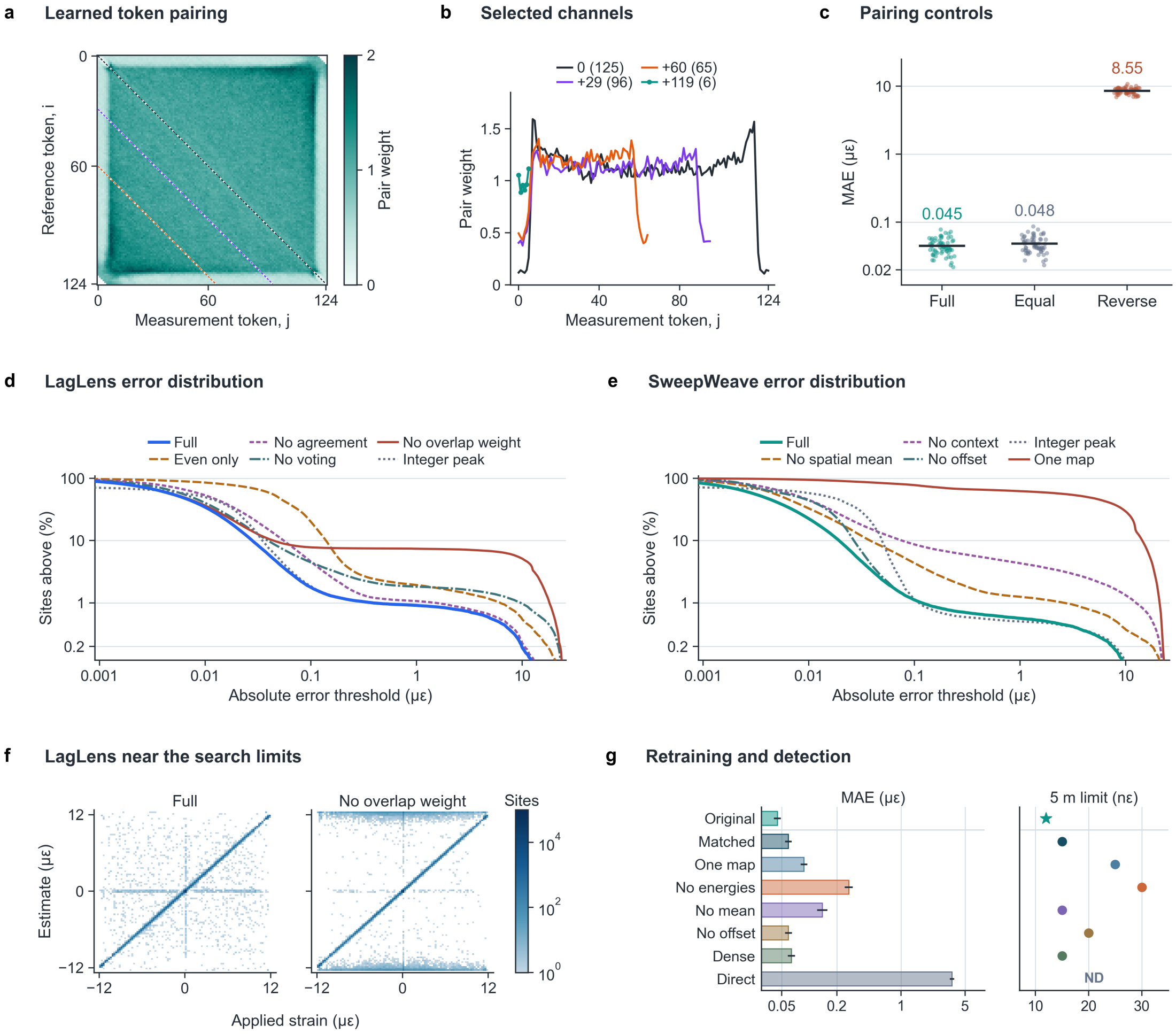

**Fig. 5 Time pairing and the rejection of false matches. a,b,** Retained pair weights and selected diagonals. **c,** Equal weights and reversed partners on 64 fibres. **d,e,** Error tails after interventions on the fitted estimators. **f,** Effect of removing the overlap penalty. **g,** Independent retraining runs. Bars show MAE with 95% fibre-bootstrap intervals. Points show bidirectional 5 m detection limits. ND indicates no sustained detection through 2,000 nε. Matched denotes the complete architecture at the ablation budget.

To separate the choice of partners from the size of their weights, we gave all retained pairs within a channel equal weight while preserving its total weight. MAE increased from 0.0450 to 0.0484 με. We then reversed the order of the measurement partners within each channel. This kept both sets of tokens and their summed energies intact but changed their correspondence. MAE rose to 8.55 με on the same 768 profiles (Fig. 5c). The fitted network therefore depends much more strongly on which samples it pairs than on small differences in their weights.

Removing the overlap penalty from LagLens raised MAE from 0.0779 to 0.931 με. Among errors above 1 με, the fraction of estimates beyond ±12 με rose from 2.28% to 82.46%. Short overlaps can produce a large score by chance. Removing the spatial vote raised MAE to 0.230 με (Fig. 5d,f).

Zeroing the second bilinear feature raised MAE to 5.934 με, whereas retraining with one map gave 0.0878 με (Fig. 5e,g). Under the same budget the complete student gave 0.0592 με. Removing the energies or the spatial mean gave 0.270 or 0.139 με. Removing the offset barely changed MAE but raised the detection limit from 15 to 20 nε. For the original student the final local training stage reduced this limit from 600 to 12 nε (Supplementary Fig. S2).

## 2.6 A single reference tracks strain during piezoelectric loading

We paired the first zero-drive acquisition with 5,500 sweeps from a nominally 61.15-m fibre driven by a piezoelectric transducer (PZT).

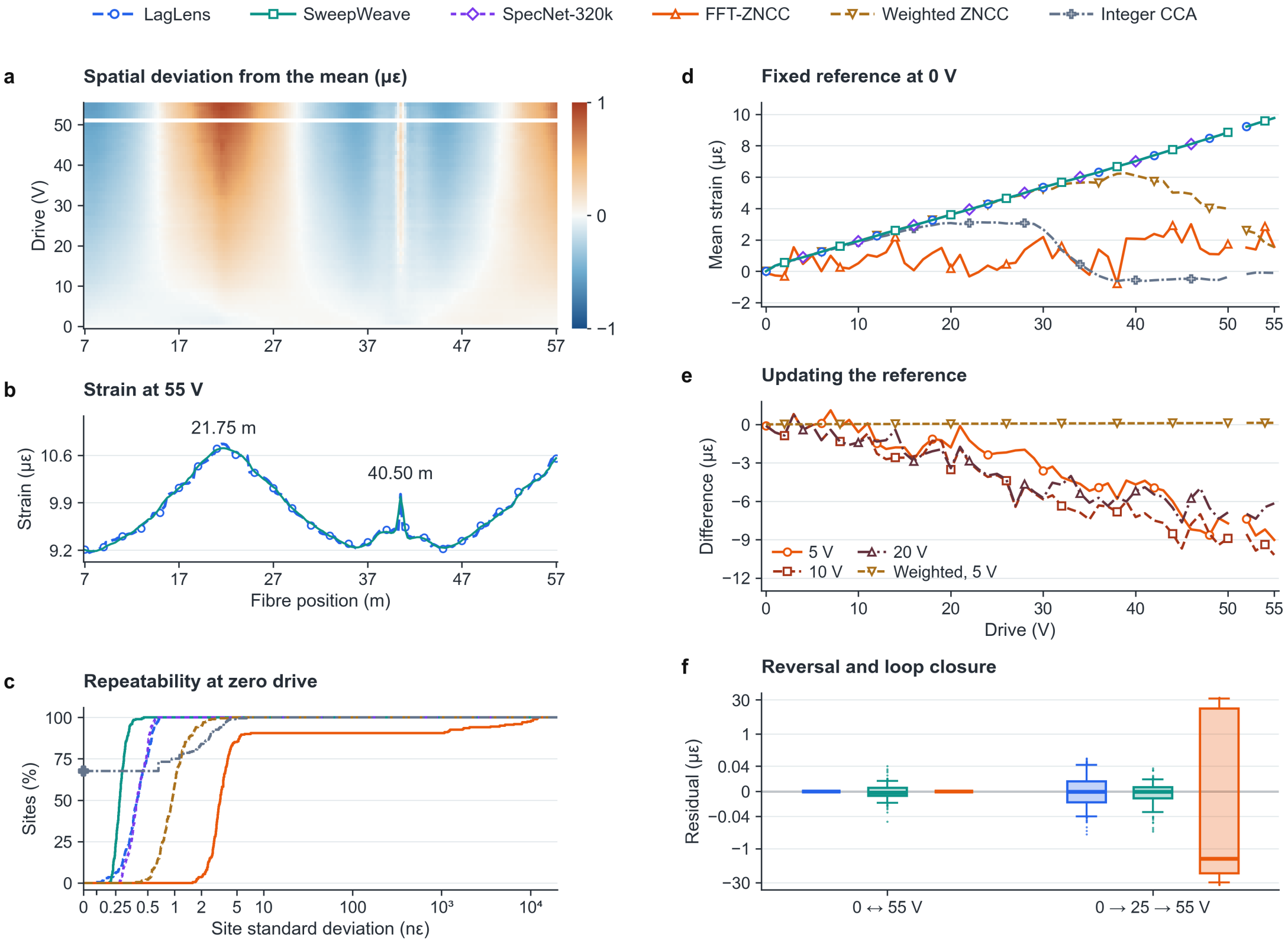

**Fig. 6 Fixed-reference measurements during piezoelectric loading. a,** SweepWeave profiles relative to the spatial mean at each voltage. White marks the missing 51 V record. **b,** Mean profiles at 55 V. **c,** Sitewise standard deviations across 99 zero-drive repeats. The scale is linear to 0.5 nε and logarithmic above. **d,** Mean of 201 sites and 100 sweeps per drive. **e,** Accumulated FFT-ZNCC minus fixed-reference SweepWeave. Weighting scales the correlation by the square root of the overlapping fraction. **f,** Mean signed reversal and closure residuals at 201 sites. Boxes show quartiles and medians, whiskers the 5th and 95th percentiles and dots the tails. The scale is linear within ±0.04 με and logarithmic beyond.

At 55 V, LagLens and SweepWeave resolved a broad maximum near 22 m and a narrow peak at 40.5 m (Fig. 6a,b). Their mean estimates were 9.764 and 9.764 με, compared with 9.768 με for SpecNet-320k.

All three gave $R^2$ above 0.9997 against voltage. With the first 55-V sweep as reference, LagLens and SweepWeave returned −9.764 and −9.765 με at zero drive.

Zero-drive repeatability was 0.435, 0.290 and 0.432 nε for LagLens, SweepWeave and SpecNet-320k (Fig. 6c). For FFT-ZNCC the median site deviation was 3.27 nε, but occasional jumps raised its root mean square to 2,176 nε. Weighting by overlap reduced this to 1.13 nε. With 5-V updates, unweighted and weighted estimates reached 0.742 and 9.887 με at 55 V (Fig. 6d,e).

Exchanging the 0 and 55-V sweeps gave mean absolute reversal residuals of less than $10^{-6}$ με for both LagLens and FFT-ZNCC, and 0.00852 με for SweepWeave. Reversal alone cannot exclude a symmetric wrong peak. Across eight intermediate voltages, mean absolute closure residuals were 0.0242, 14.996 and 0.0137 με, respectively (Fig. 6f and Supplementary Note 3). These comparisons test consistency without an independent strain standard.

## 2.7 Decoder adaptation reduces disagreement on curing epoxy

The public optical backscatter reflectometry (OBR) archive contains 995 adjacent scan pairs for four epoxy moulds.[38–40] We fitted the SweepWeave decoder on three moulds and held out the fourth. We first considered positions within each nominal mould interval and corrected increments up to 792.943 με in magnitude. Averaging over sites within pairs, then pairs within moulds and finally the four moulds gave a mean absolute difference (MAD) of 36.53 με after adaptation, compared with 223.27 με before adaptation and 54.84 με for zero prediction.

In the 20-cm mould we examined the pair with the most sites between 333 and 792.943 με in absolute increment (Fig. 7a–c). The adapted network followed the main contraction but underestimated some excursions. It improved on zero prediction in three moulds. In the 40-cm mould it gave 77.15 με against 65.22 με for zero (Fig. 7d). Reducing the LagLens aperture from 21 to seven sites increased the four-mould MAD from 118.21 to 148.26 με.

Across the 339,443 eligible readings, the adapted estimate had a pooled MAD of 34.82 με, a median absolute difference of 3.01 με and $R^2$ of 0.126 (Fig. 7e). In the 333–792.943 με group it recovered the sign at 80.9% of positions, but only 20.6% of estimates were within 20% of the reference magnitude (Fig. 7f). Directional agreement alone overstates quantitative recovery.

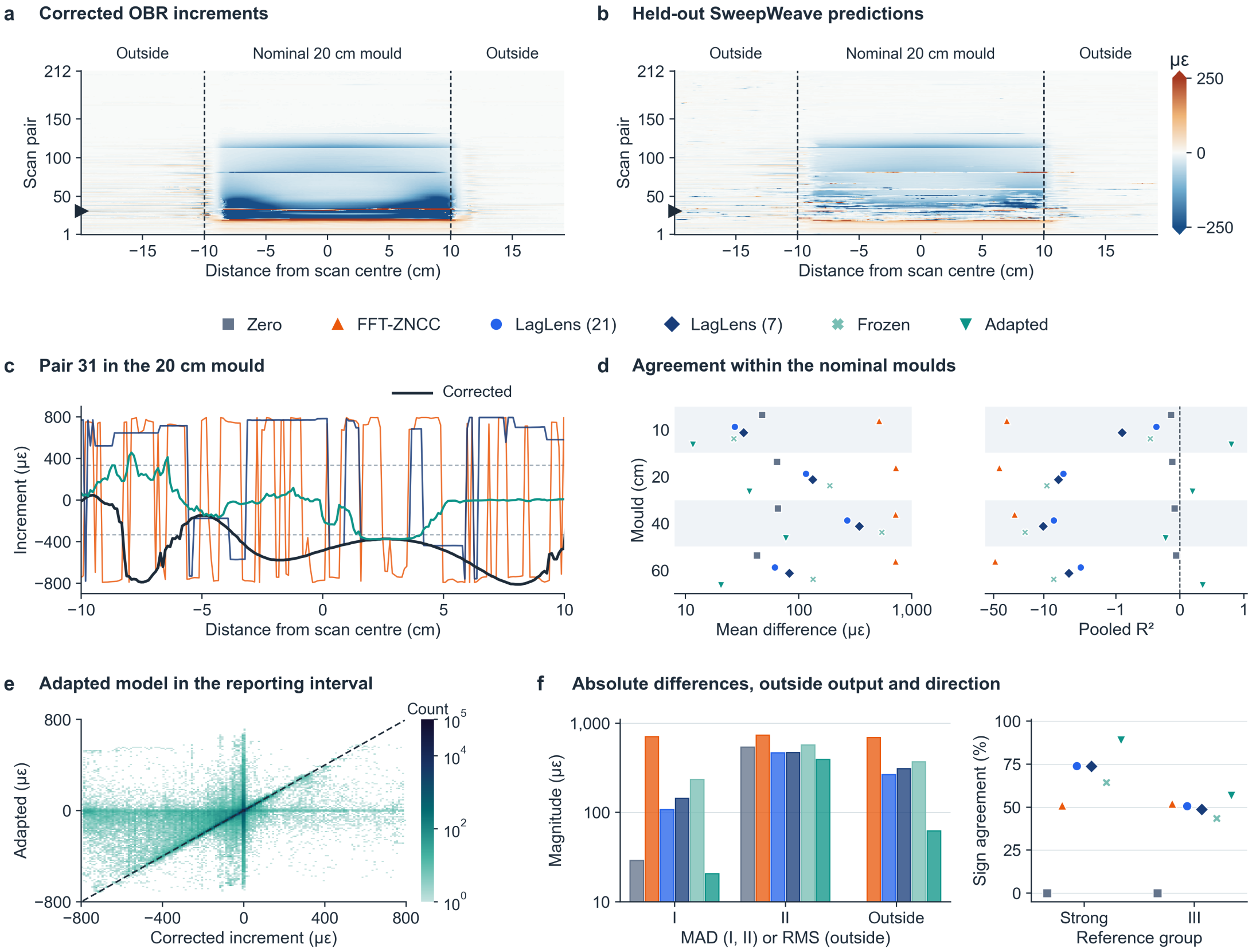

**Fig. 7 Strain increments during epoxy curing across four moulds.** **a,b,** Corrected and predicted increments in the held-out 20-cm mould. Dashed lines mark nominal boundaries. **c,** Scan pair 31. **d,** Pair-averaged MAD and pooled $R^2$ by mould. **e,** Joint density in the nominal intervals up to 792.943 με. **f,** MAD below and above 333 με within that limit, external output RMS and sign agreement for strong and out-of-range increments. Numbers after LagLens indicate vote width.

The full archive retained all 537,590 finite readings. Of these, 31,993 exceeded the nominal interval and 30,306 reached or exceeded the full 832.923-με sweep. Most of the latter lay beyond a nominal mould end. The untruncated pooled MAD was 159.25 με after adaptation versus 167.92 με for zero prediction. Outside regions cannot be assumed strain-free or equally reliable (Supplementary Fig. S4).

## 2.8 Arithmetic cost and latency with resident and transferred inputs

The estimated costs per pair were 0.534 GFLOP for SweepWeave, 0.622 for SpecNet-320k, 1.040 for LagLens, 1.483 for FFT-ZNCC and 2.392 for direct sliding correlation. Across 288 profiles entirely within the original ±40% window, their MAEs were 0.0090, 0.0145, 0.0141, 7.342 and 0.1974 με, respectively. Overlap weighting reduced FFT-ZNCC error to 0.0447 με (Supplementary Fig. S1).

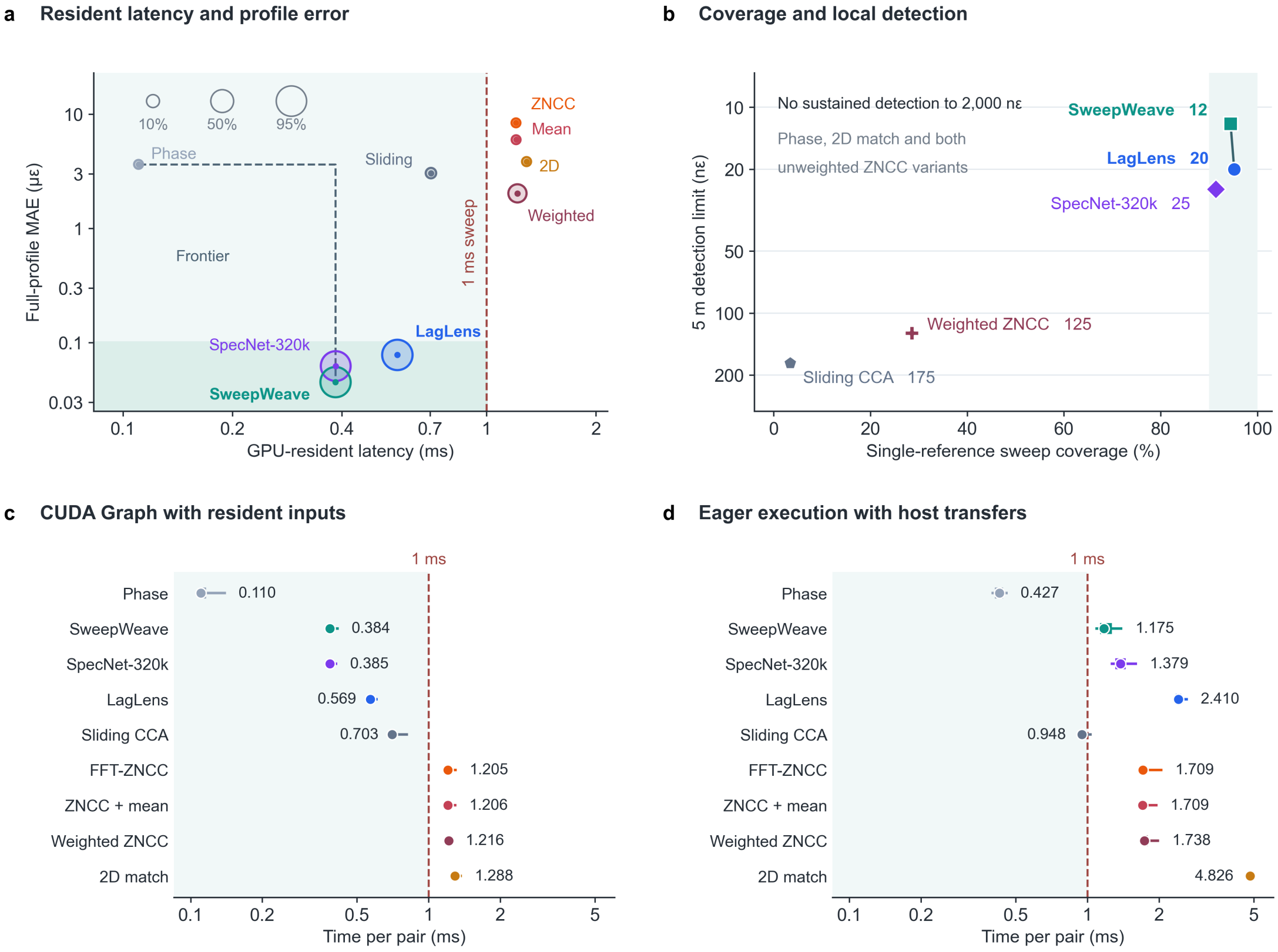

**Fig. 8 Accuracy, sweep coverage and single-pair latency.** **a,** Marker area above a common minimum encodes contiguous sweep coverage. The stepped line minimises resident time and MAE. **b,** The line joins non-dominated combinations of coverage and detection limit. **c,d,** Median, interquartile interval and 5th–95th percentiles over 1,000 resident replays and 100 eager calls with host transfers per method. Dashed vertical lines mark one sweep period.

Phase and SweepWeave lay on the measured latency–error frontier. LagLens and SweepWeave traded coverage against detection limit (Fig. 8a,b). Resident medians were 0.3844 ms for SweepWeave, 0.3848 ms for SpecNet-320k and 0.5686 ms for LagLens. The two neural timings overlap substantially. Eager inference with host transfers took 1.175, 1.379 and 2.411 ms, respectively (Fig. 8c,d). Only the resident paths of these three implementations met the 1-ms sweep period.

# 3. Discussion

Distributed strain can be recovered without constructing local spectra or correlation surfaces. Conventional spectral pipelines and many learned estimators operate on these intermediate representations.[1–3,8–13,30–33] LagLens instead uses the phase accumulated over a delay to select each position. SweepWeave learns the spatial filters and time pairing from raw sweeps. The two estimators give similar profiles on the PZT data, but their different use of spatial information becomes important near sharp boundaries.

The usable range depends on which matches the estimator can reject. Phase increments become ambiguous under large excursions,[14–19] while a spectral search can score short overlaps highly even for unrelated signals.[20–28] The unrestricted correlator often selected such peaks. Penalising small overlaps restored sensitivity near zero but reduced the chance of selecting a genuine large displacement. LagLens combines overlap weighting with phase agreement and neighbourhood votes. SweepWeave learns to score the same displacement across positions. Its advantage over a spectral front end was modest under matched training, and SpecNet-320k recovered some steps and uniform loads more accurately.

The two bilinear responses can peak at different channels (Fig. 1d). Errors after disabling one response were therefore poor predictors of the performance of a retrained model. Sparse pairing lowered the estimated cost from 4.254 to 0.534 GFLOP, although the dense control covered a slightly wider uniform range than its matched sparse counterpart. These operation counts do not predict memory traffic or transfer overhead.[29]

Near the sweep limit the common aperture contracts and spatial support matters. A single step, a pair of defects and a small increment over 5 m test different properties. The median interpolated 10–90% width was 0.202 m for both waveform methods, close to the 0.20 m interpolation floor of a 0.25-m grid. SweepWeave separated two positive 0.5-m sections at gaps of 1.50 m or more by a valley criterion. Requiring both peaks to retain half their amplitude removed this guarantee (Supplementary Fig. S3). In the epoxy records,[38–40] adaptation improved average agreement but could not consistently restore the largest contractions.

A common residual sweep distortion of $5 \times 10^{-4}$ raised both errors above 2 $\mu\varepsilon$, compared with less than 0.08 $\mu\varepsilon$ at $10^{-4}$. Deployment therefore requires calibration and timing of the complete acquisition path. Independent strain standards could help distinguish optical fading from estimator error at sharp transitions.

# 4. Materials and methods

## 4.1 Optical model and shift convention

Let n index N equally spaced optical frequencies, with detuning $f_n = B(n/N - 1/2)$ from the carrier $\nu_0$. A reference sweep and a measurement sweep are acquired on the same grid. We use a round-trip phase coefficient $\kappa = 4\pi n_g/c$, group index $n_g = 1.5$, $c = 3 \times 10^8$ m $s^{-1}$ and $\nu_0 = c/(1,550\ \text{nm})$. In the following equations $\varepsilon$ is the numerical strain in microstrain and $\eta = 0.787$ is the effective strain coefficient. Define the accumulated change in effective length by

$$D(z) = 10^{-6}\eta \int_0^z \varepsilon(s)\,\mathrm{d}s. \tag{1}$$

For a scatterer at $z_j$, its static carrier phase is included in $\varphi_j$. With this convention the simulated real beat samples are

$$x_r[n] = \sum_j a_j \cos\left(\phi_j + \kappa f_n z_j + \psi_{rjn}\right) + e_r[n], \tag{2}$$

$$x_m[n] = \sum_j a_j \cos\left(\phi_j + \kappa f_n z_j + \kappa(\nu_0 + f_n)D(z_j) + \psi_{mjn}\right) + e_m[n]. \tag{3}$$

Here $a_j$ is scattering amplitude, $\psi$ includes an acquisition phase and the laser phase difference across the propagation delay, and e is additive noise. We neglect changes in temperature. The scatterers are shared by the two sweeps.

Within a uniformly strained interval, $D(z)$ is affine in z. Its intercept gives a phase common to that interval. Its slope changes the phase difference between scatterers separated by $\Delta z$ by $\kappa(\nu_0 + f_n)\eta\varepsilon 10^{-6}\Delta z$. A frequency shift $\Delta\nu$ in the reference changes that same phase difference by $\kappa\Delta\nu\Delta z$. Equating the two and neglecting $f_n$ relative to $\nu_0$ gives

$$\Delta\nu \simeq \nu_0 \eta\, 10^{-6}\varepsilon, \qquad \varepsilon_B = \frac{10^6 B}{\nu_0 \eta}, \qquad \frac{\varepsilon}{\varepsilon_B} \simeq \frac{\Delta\nu}{B}. \tag{4}$$

Thus positive strain aligns the measurement with a later reference sample in an increasing sweep. A shift of 152.32 MHz corresponds to 1 $\mu\varepsilon$. The available common bandwidth is approximately $B - |\Delta\nu|$ for $|\Delta\nu| < B$. At equality there is no common band to match. Throughout, the percentage of the sweep refers to a one-sided optical frequency shift, independent of the fraction of the fibre covered by the output.

At 2 GHz we use 50,000 samples per 1-ms sweep at 50 MHz. We assume linear optical frequency sampling. Each estimator accepts the reference followed by the measurement and returns values at 0.25 m intervals from 0.25 to 62.75 m.

## 4.2 LagLens alignment and spatial selection

We average successive blocks of ten samples to obtain $M_0 = 5,000$ samples per sweep. To reduce persistent reflections, we demean the traces and fit a common linear predictor. Each row of X contains samples $t - 72$ through $t - 25$ and the corresponding entry of y is sample t. Pooling complete rows from both sweeps, we solve

$$(X^{\mathrm{T}}X + \lambda I)\beta = X^{\mathrm{T}}y, \qquad \lambda = 0.03(X^{\mathrm{T}}X)_{11}. \tag{5}$$

We subtract the prediction using zero padding at the start, centre each residual and divide by its sample standard deviation. For candidate $k = -238, \ldots, 238$ we set $h = 20k$ and $M = M_0 - |h|$. Let u and v denote the aligned residuals. We drop the first $\max(h,0)$ reference samples and the first $\max(-h,0)$ measurement samples and keep M samples from each.

For each internal delay $d$ from 0 to 512 the sums below run from $t = 0$ to $M - d - 1$. Empty sums are zero. The candidate displacement $h$ is held fixed as $d$ changes.

$$P_d = \sum_t (u_{t+d} v_t + v_{t+d} u_t), \qquad Q_d = \sum_t (u_{t+d} v_t - v_{t+d} u_t), \tag{6}$$

$$E_d = \sum_t (u_{t+d} u_t + v_{t+d} v_t). \tag{7}$$

The critical distinction is between the relative shift $h$, which changes the alignment of the two records, and the delay $d$, which probes the beat frequency of the aligned signals. For a trial shift of $k = 58$, $h$ is 1,160 and the overlap is 3,840 samples. A product at $d = 512$ then contains 3,328 terms. At $k = 238$ the overlap is only 240 samples and there is no product at $d = 512$.

For two aligned cosines at one position, averaging their product suppresses the term at twice the beat frequency. The sum of the two cross-products then carries a cosine of the internal delay phase, and their difference carries its sine. This retains the two components of a local phase difference. The compressed frequency spacing is $B/M_0$. At location $z$ in metres the delay phase is $\theta = \kappa z d B/M_0 = 2\pi d z/250$. We therefore compute

$$R_k(z) = \frac{\sum_d w_d (P_d \cos\theta + \mathrm{i} Q_d \sin\theta)}{\max(1, \sum_d w_d E_d \cos\theta)}. \tag{8}$$

We use a Gaussian weight $\exp[-(0.17 \times 2\pi d/250)^2/2]$, halved at $d = 0$ to account for the even extension. The finite delay aperture, this taper and the available overlap all determine spatial selectivity. Larger values of $d$ discriminate nearby positions more strongly but have fewer products at large $|h|$. For example, at the endpoint only 240 compressed samples overlap. Delays of 240 samples or more then contribute nothing.

To favour a local match with consistent phase on both sides of $z$, we set $r = \min(1, |R|)$ and compute $g_j$ as the real part of $R(z - 0.25j)$ times the complex conjugate of $R(z + 0.25j)$, clipped to $[-1, 1]$. Missing pairs contribute zero to $g_j$.

## 4.3 LagLens scoring and continuous readout

Suppressing the position and candidate indices, the local score is

$$S = \left(\frac{M}{M_0}\right)^{0.45} \left[-\ln(1.005 - r) - \ln(1.01 - g_1) - \frac{1}{2}\ln(1.01 - g_2)\right]. \tag{9}$$

We convert $6S$ to a probability vector by applying a softmax over $k$. Let $A$ be the average of these probabilities over the valid entries of a window spanning 21 positions and three candidates. We add $\ln(1 + 150A)$ to $S$, then smooth the candidate axis with weights $(1, 2, 1)/4$ and replicate the boundary scores. Let $a$, $b$ and $c'$ be the smoothed scores to the left of, at and to the right of the maximum $k^*$. A parabola through the three values gives

$$\delta = \mathrm{clip}\left(\frac{c' - a}{2\max(2b - a - c', 10^{-8})}, -0.5, 0.5\right), \qquad \hat{\varepsilon} = (k^* + \delta)\frac{\varepsilon_B}{250}. \tag{10}$$

We set $\delta = 0$ at either endpoint. The grid interval is 0.05252 $\mu\varepsilon$. Since the delay products reuse samples across many candidates, we evaluate them in blocks and subtract contributions from invalid boundaries. This yields the finite sums in equations (6) and (7) without materialising every shifted sweep. The coefficients were fixed from development simulations. The predictor is estimated anew from the input pair, and no trained weights enter LagLens.

## 4.4 SweepWeave waveform encoder and pairwise features

A learned linear map reduces every ten samples to one scalar. Layer normalisation over all 5,000 values includes a learned gain. After padding by 260 samples on each side, a shared 560-sample linear filter bank with stride 40 produces 125 tokens per sweep. Its 502 outputs at each step form a two-component vector for each of 251 positions.

At a fixed position let $q_i$ and $k_j$ denote the two-component reference and measurement tokens. Two learned $2 \times 2$ matrices $H_1$ and $H_2$ form all pairwise products. For channel m, a learned sparse set $\Omega_m$ pools the pairwise array using non-negative weights given by squared coefficients,

$$F_{m\ell} = \sum_{(i,j)\in\Omega_m} w_{mij}^2 \, q_i^{\mathrm{T}} H_\ell k_j, \qquad \ell \in \{1,2\}. \tag{11}$$

Two further features replace the bilinear term by the squared norm of $q_i$ or $k_j$, respectively. The same weights therefore describe the energies of both sweeps. Each of 239 channels combines at most 125 of 15,625 time pairs. The pair indices are fixed after pruning. There is no input-dependent search over shifts. All four features are normalised together to unit Euclidean norm with a floor of $10^{-6}$. A learned scalar encoding the channel index supplies a fifth input to the decoder.

## 4.5 Neural decoder and staged training

A $1 \times 1$ convolution followed by two $3 \times 3$ convolutions produces eight hidden features. Each layer uses a sigmoid linear unit. A $1 \times 1$ projection gives local logits l. We concatenate the hidden features with ten times the channel softmax of l and ten times its spatial mean, broadcast over position. Two $3 \times 3$ convolutions with spatial dilations three and two and a $1 \times 1$ output layer predict a score correction u and an offset v. With learned channel centres b and scale $\alpha$, the continuous readout at each position is

$$p_m = \frac{\exp[1.5(l_m+u_m)]}{\sum_j \exp[1.5(l_j+u_j)]}, \qquad \hat{\varepsilon} = \sum_m p_m \, (b_m + \alpha \tanh v_m). \tag{12}$$

The channel centres start at integer multiples of $\varepsilon_{\mathrm{B}}/125$ around zero. All 319,047 parameters belong to a single inference graph. Shrinking the hidden decoder width from 16 to eight reduces the estimated count from 1.388 to 0.534 GFLOP per pair. Most parameters reside in the shared encoder, so the change reduces the parameter count by only 2.2%.

We first trained a 16-channel teacher in stages. Adjacent equal and opposite strain sections localised the perturbation of accumulated optical path. A two-component autoencoder learnt spatial filters from the waveform differences at each centre. For each uniform training level, we formed the matrix of inner products between non-overlapping segments of the two sweeps. We estimated its leading direction across realisations by power iteration. At initialisation we retained absolute coefficients above 35% of the channel maximum. These auxiliary tasks require known simulated loads. Neither target spectra nor LagLens outputs enter these tasks.

Joint training ran for 6,400 updates with a final channel cross-entropy, 0.25 times the local cross-entropy and 0.35 times a robust regression loss R. For prediction error e in $\mu\varepsilon$ we used

$$R(e) = \mathrm{smoothL1}_{0.015}(e) + 0.15\ln[1 + (e/0.02)^2]. \tag{13}$$

Within each channel we retained squared pair weights at least 5% of the maximum and padded the retained arrays to length 125. The teacher then trained for 2,800 updates on R. We held the waveform encoder and pairwise features fixed and distilled local scores, final scores and offsets into the eight-channel decoder. Three stages used 2,560, 3,840 and 4,608 simulated pairs. Development checkpoints were selected at 4,000, 10,400 and 5,600 updates, respectively.

An initial detection test revealed missed negative changes. We added a fourth stage using 4,096 new simulated pairs with extra supervision inside short sections of length 1–8 m and magnitude 0.01–1.5 με, of either sign. We selected step 3,200 of 3,600 on development data. We then repeated the detection test on fresh fibres. Inference uses the student alone.

## 4.6 Simulation and independent test sets

For training we used an approximate simulator with 61.15 or 63-m fibres, random scattering, grouped propagation delays, linewidths up to 10 kHz and signal-to-noise ratios of 20–36 dB. For evaluation we summed the scatterers at the full sampling rate using equations (1)–(3). Positions were uniform, phases uniform on $[-\pi, \pi]$ and amplitudes Rayleigh distributed with unit scale. We used 40 or 80 scatterers per metre. An end reflection had amplitude 0, 0.5, 1 or 2 times the square root of the scatterer count. Each acquisition had an independent Wiener phase path with increment variance $2\pi \times 5,000/(50 \times 10^6)$. Linear interpolation supplied each scatterer’s delayed phase. Independent Gaussian noise gave a 25-dB signal-to-noise ratio.

The primary fibres used seeds 961400–961463 and the replication used 1382400–1382463. Each shared its unloaded reference across 12 conditions covering zero, uniform and near-limit loads, smooth and steep sinusoids, mixed sections, varying widths, random blocks, fibre ends, small and large steps and superposed sinusoids. Development fibres used seeds 43040–43055. For the ablations we disabled individual terms without updating other parameters. We checked the intact implementations against the stored estimates.

We treated a step boundary as a pair of adjacent output sites with different prescribed values in the large-step profiles. We measured distance in sampling intervals from the nearer member of the nearest such pair. The edge contribution is the sum of absolute errors at distance zero divided by the sum across all sites in these profiles.

## 4.7 Testing the geometry of learned time pairs

For every nonzero coefficient in equation (11) we recovered the two token indices from the stored row-major pair index. We compared the index difference with the channel number counted from the centre of the 239-channel array. For the first control we replaced the squared weights on each support by their channel mean. For the second we kept these equal weights, ordered each channel’s retained pairs by reference index and reversed only the list of measurement indices. This permutation preserves both token sets and the two pooled energies used to normalise the bilinear features. We reran the same frozen decoder on all 768 profiles without updating the model. These two controls were designed after inspecting the trained weights.

## 4.8 Operational definitions of range and resolution

We tested zero and 79 magnitudes in both directions on 64 fibres. Each sign had to pass at 95% of the 201 sites from 7 to 57 m pooled across fibres, at every tested magnitude up to the reported limit. The tolerance was $\varepsilon_{\mathrm{B}}/125$. LagLens was capped at its outer candidate even if a larger input passed within tolerance. The lower directional pass rate was 99.04% at that cap. For SweepWeave it fell from 95.40% at 12.40 με to 89.79% at 12.425 με.

For spatial recovery we drew section centres uniformly between 12 and 51 m and balanced the loading signs. We scored the nearest output to the centre. At least 90% of 96 fibres had to recover the amplitude to within 10% at the stated length and every longer tested length. We tested 20 lengths from 0.25 to 8 m at 0.5, 1 and 5 με. At 0.5 με, the limits were 1.20 m and 1.10 m. A separate set of 96 fibres tested local loading at 12.4 με. This single-section criterion differs from optical range resolution and from the spacing required to distinguish two separate defects.

## 4.9 Small changes and false alarms

For each of 320 calibration fibres, we compared six disjoint pairs of unloaded measurements at the site nearest the centre of a prospective 5-m section. The empirical 97.5th percentile of absolute differences, rounded up to the next observed value, was 6.628 nε for LagLens and 5.516 nε for SweepWeave. On 128 validation fibres, the false-alarm fraction was 2.60% for both. We subtracted the first unloaded measurement and tested 41 positive and 41 negative increments spanning 0.5–2,000 nε. A detection required the correct sign and a magnitude strictly above threshold. The detection limit required at least 95% success in both directions at that and every higher tested magnitude. After the additional training stage we checked the locked thresholds on 128 further fibres with seeds 8531200–8531327. The corresponding false-alarm fractions were 3.78% and 3.91%. For the sliding-product comparator, separate calibration gave a threshold of 52.52 nε and a false-alarm fraction of 2.73%.

## 4.10 Changes in bandwidth and fibre length

For $r = B/(2\ \mathrm{GHz})$ we mapped $z$ to the model coordinate $rz$. We retained positions $0 < rz < rL$ at intervals of 0.25 in that coordinate and multiplied predicted strains by $r$, following equation (4). Thus the physical output pitch was $0.25/r$ m. For each length we shared fibre and noise realisations across bandwidths. The first grid used 32 fibres per length. Each fibre supplied zero load, uniform loads of ±10%, ±30%, ±60% and ±90% of $\varepsilon_B$, one section at 25% of either sign, one sinusoid at 12% and two sections at +18% and −22%. We regenerated the waveforms at each bandwidth.

For condition-specific training we retained valid positions before decoding. The fixed programme used the same load specification. The random programme drew four uniform magnitudes from 3.5–16%, 17–40%, 41–73% and 74–90% and used both signs. We randomised the section boundaries and sinusoid phase. Magnitudes ranged from 8–36% for one section, 4.5–21% for the sinusoid and 8–28% for each of two oppositely signed sections.

Each fit started from the original student and used 48 training and 16 validation fibres per condition. We used 480 AdamW updates with batches of 12, zero weight decay and cosine annealing from 0.0007, or 0.00007 for centres and offset scale. The loss summed smooth L1 with transition parameter $\beta = 0.005$, $0.015 \ln[1 + (e/0.01)^2]$ and 0.02 times nearest-channel cross-entropy in model units. We selected the lowest validation MAE among checkpoints every 60 updates. Each test set used 16 separate fibres per length. No fitted decoder was replaced by its starting weights on the basis of test performance.

## 4.11 PZT acquisitions

A phase modulator and wavelength selector produced nominal 2-GHz sweeps around 1,550 nm in 1 ms. The fibre end reflection indicated 61.15 m. The 5–56-m section was wound on a cylindrical PZT. We analysed the common 7–57 m interval at 0.25-m spacing. A balanced photodetector and oscilloscope recorded 50,000 real samples per sweep at 50 MS/s. We used the archived grid without further resampling. The records do not specify upstream sweep linearisation. At 0–50 and 52–55 V in 1-V steps, 100 consecutive sweeps were acquired per setting. We paired each with the first 0-V sweep and fitted voltage means by least squares with an intercept. Repeatability is the root mean square across sites of the sample deviations over zero-drive sweeps 2–100. For closure we subtracted the increments via 10–45 V in 5-V steps from the direct 0–55 V estimate, matching sweep numbers at intermediate and final drives. Relay estimates used successive multiples of 5, 10 or 20 V below the target. Repeats are correlated.

## 4.12 OBR representation and held-out moulds

The 10, 20, 40 and 60 cm epoxy moulds provided 233, 212, 250 and 300 adjacent sweep pairs, respectively.[38–40] The OBR files contain complex samples indexed by delay. We multiplied the S-polarisation samples by their frequency-dependent phasors and summed over delays at 50,000 frequencies spanning the central 124.913524 GHz. We retained the real part and divided each sweep by its root mean square. This Fourier synthesis is specific to the archived data format.

We interlaced four 4-mm grids offset by 1 mm. With the archive conversion of 6.668 $\mu\varepsilon\ \mathrm{GHz}^{-1}$, 95.2% of the bandwidth corresponds to 792.943 με. We placed nominal intervals of the stated mould lengths around the archived scan centres. We split absolute reference increments at 333 and 792.943 με and evaluated the exterior separately. Short-aperture LagLens selected five or seven sites using only the other three moulds. Boundary shifts of ±10 mm tested sensitivity to unknown clamp positions.

For each held-out mould, we restored the original network and trained only its decoder for 600 AdamW steps. Each batch contained two examples per training mould and two simulated examples. We weighted the mean simulated loss by 0.65 relative to the measured loss. Each loss combined final and local soft-label cross-entropies with weights 1 and 0.25 and regression as in equation (13) with $\beta = 0.025$ and weight 0.55. The learning rates decayed by a cosine schedule from 0.0006 and 0.00003 for the main and readout parameters. Training masked labels outside the nominal interval. Testing retained all finite readings. We used one fixed run per fold, with random seed 15236 plus the held-out mould length in centimetres.

## 4.13 Spectral, phase and neural comparators

The STFT used a 10,000-sample Hann window, a hop of 25 samples and no centre padding. We retained magnitude bins 1–251 and the first 1,600 complete frames. We standardised each entire magnitude sequence once. Let R and T denote these reference and test sequences at position z. We evaluated

$$C_z(s) = \sum_{j=\max(0,-s)}^{\min(1599,1599-s)} R_z[j+s]T_z[j], \qquad -800 \le s \le 800. \tag{14}$$

The sum uses direct sliding products without circular wrapping, shift-dependent normalisation or transform-based acceleration of the correlation. We recomputed the two highest scores in double precision and returned the winning integer shift times $\varepsilon_{\mathrm{B}}/2{,}000$. This gives 0.006565 με per shift and ±5.252 με nominally. The contiguous 95% range in the uniform-load test was only ±0.45 με for this implementation. Its shortest recovered section at 1 με was 0.80 m. At 5 με it did not meet the criterion through 8 m. These limits depend on the window, step size and decision rule.

The phase method uses adjacent unwrapped phase differences from a Hamming-tapered full-sweep transform. For FFT-ZNCC we centred the Hann window at 2,000 points spaced by 25 samples, padded the ends with zeros and divided by the norm of the observed window. A 4,096-point FFT gives linear correlation without circular wraparound. Each shift uses its own overlap mean and variance. We searched ±1,904 shifts and interpolated the peak as in equation (10). Controls average three neighbouring outputs or multiply the score by the square root of the overlap fraction. The two-dimensional matcher adapts spatial–spectral template search.[25] SpecNet-320k replaces waveform encoding with magnitude spectra and a learned projection. Supplementary Notes 1 and 2 give the implementation and matched training protocol.

### 4.14 Computation and uncertainty

We timed one pair at a time on an RTX 5090 using PyTorch 2.10.0 and CUDA 13.0. Each method used the same 100 pairs, without a cached reference. We randomised call order and synchronised each call. Resident CUDA Graph timings include device copies. Host timings include eager execution and both transfers. Estimated arithmetic counts a real multiply–accumulate as two operations and a real FFT as $2.5N \log_2 N$. We report CPU times and cost components separately. The first resident benchmark in Fig. 1a preceded the nine-method rerun in Fig. 8.

We compared simulations against prescribed strain. For OBR the primary MAD gives equal weight to each eligible pair within a mould and to each mould. Pooled results weight each reading equally. We resampled whole fibres 10,000 times for the original comparisons and 20,000 times for matched training. For Fig. 4d, resampling within each length kept bandwidths paired. Confidence intervals describe test-fibre variation conditional on the fitted weights.

## Data availability

The OBR measurements and corrected reference data are available from Heinze and Echtermeyer at https://doi.org/10.5281/zenodo.1228686.[39] Source data for the figures accompany the manuscript files. The processed PZT profiles and numerical summaries are included in the source data. Requests for the original recordings may be addressed to the corresponding authors.

## Code availability

The accompanying anonymous review archive contains the point-scatterer simulator, inference code, trained weights, test-set reconstruction, OBR analysis and timing scripts. Its README specifies dependencies, seeds and commands. Figure source data and plotting scripts accompany the manuscript.

## Acknowledgements

This work was supported in part by the National Natural Science Foundation of China under Grant 62322503 and Grant 62675025.

## Author contributions

Zikang Liu led the study, developed the methods, conducted the simulations and data analysis, prepared the figures and wrote the initial manuscript. Weilin Xie contributed to the research design, supervised the study and helped revise the manuscript. Xiang Zheng, Yide Huang, Zhaoheng Liu, Bowen Li, Congfan Wang, Qiang Yang, Wei Wei and Yi Dong contributed to the research and participated in scientific discussions.

# Competing interests

The authors declare no competing interests.

# Correspondence

Correspondence and requests for materials should be addressed to Weilin Xie (wlxie@bit.edu.cn) or Qiang Yang (7520250170@bit.edu.cn).